\documentclass[aip,jcp,amsmath,amssymb,reprint,floatfix]{revtex4-2}

\usepackage{longtable}
\usepackage{graphicx}
\usepackage{bm}
\usepackage{color}
\usepackage[T1]{fontenc}
\usepackage{mathptmx}
\usepackage{etoolbox}
\usepackage{hyperref}
\hypersetup{hidelinks}

\newcommand{\comment}[1]{}

\newcommand{\MACEOFF}{{\sc{}MACE-OFF24(M)}}
\newcommand{\GAFF}{{\sc{}GAFF}}
\newcommand{\OPLSAA}{{\sc{}OPLS}}

\makeatletter
\def\@email#1#2{%
 \endgroup
 \patchcmd{\titleblock@produce}
  {\frontmatter@RRAPformat}
  {\frontmatter@RRAPformat{\produce@RRAP{*#1\href{mailto:#2}{#2}}}\frontmatter@RRAPformat}
  {}{}
}%
\makeatother

\renewcommand{\selectlanguage}[1]{}

\begin{document}

\title{Towards more accurate transferable machine-learned interatomic potentials: chemistry-dependent errors in organic liquid thermodynamics}

\author{Imogen Daisy Smith}
\author{Marcello Sega}%
\email{m.sega@ucl.ac.uk}

\affiliation{
Department of Chemical Engineering and Sargent Centre for Process Systems Engineering, University College London, Torrington Place, WC1E 7JE, London, United Kingdom
}%

\date{\today}

\begin{abstract}
Machine-learned interatomic potentials (MLIPs) offer a route to simulations with ab initio accuracy at orders of magnitude lower computational cost, but their development for condensed-phase applications requires identifying systematic deficiencies in their description of intermolecular interactions. Here, we use \MACEOFF{}, a short-range transferable force field for organic molecules, to evaluate density, isothermal compressibility, volumetric expansion coefficient, enthalpy of vaporisation and surface tension, starting from a benchmark of 146 neat organic solvents from the Virtual Chemistry database. Comparison with experimental data and an empirical force field through molecular clustering reveals a pronounced dependence of prediction errors on molecular chemistry, with particularly large overestimations of thermodynamic response functions and underestimations of surface tension for halogenated compounds and flexible aliphatics, contrasting with the considerably better description of response functions in polyfunctional hydrogen-bonding liquids. These findings, together with an analysis of the training dataset, motivate chemically targeted sampling of bulk and interfacial configurations, alongside an assessment of the choice of reference electronic structure method and interaction range.

\end{abstract}

\maketitle

\raggedbottom

\section{Introduction}

From solvent selection and mixture formulation to chemical separations, drug development and biomolecular assembly, the prediction of condensed-phase thermodynamic properties is a fundamental challenge across chemistry, chemical engineering and molecular science\cite{vangunsterenBiomolecularModelingGoals2006,tillotsonMolecularModellingThermophysical2023}.
These properties are governed by interactions
with characteristic energies ranging from the order of the
thermal energy (about 25 meV at room temperature) to about
100--300 meV for typical hydrogen bonds
\cite{rezacS66WellbalancedDatabase2011}.
Predicting these properties directly from electronic structure
calculations is challenging not only because of their computational
cost, but also because of
the required accuracy. Much of the historical development of molecular electronic structure methods has been driven by the description of
chemical bonding and conformational transitions, involving
considerably larger energy scales than the thermal energy, chemical accuracy being 1 kcal/mol, or about 43 meV
\cite{popleQuantumChemicalModels1999,tealeDFTExchange2022}.
Furthermore, dispersion forces originate from electron
correlation and their accurate description requires particular
care\cite{grimmeDispersionCorrectedMeanField2016}.
Finally, the complex behaviour of liquids often arises from the
competition between comparable enthalpic and entropic contributions, requiring sampling large configurational spaces. Liquid thermodynamics thus provides a
stringent test of both electronic structure methods and
interatomic potentials\cite{allenComputerSimulationLiquids2017}.

To circumvent the computational cost of electronic structure
calculations, molecular simulations of liquids have traditionally
relied on empirical force fields, which replace the electronic
structure problem with parameterised effective bonded and nonbonded
interactions, the latter commonly fitted to experimental
condensed-phase data
\cite{jorgensenDevelopmentTestingOPLS1996b}.
Despite their success, systematic deviations remain in the description
of many systems, notably polyhalogenated compounds, dielectric and interfacial properties
\cite{calemanForceFieldBenchmark2012a}, transport properties of
hydrogen-bonding liquids\cite{smithInsightsVirtualChemistry2025},
and interactions between unlike molecules
\cite{boothroydDevelopmentBenchmarkingOpen2023}. 
One route towards overcoming these limitations has been the
development of more sophisticated functional forms incorporating
electronic polarisation, particularly for polar molecular liquids
and ionic liquids
\cite{anisimovPolarizableEmpirical2007,bedrovMolecularDynamics2019,
golovizninaTransferablePolarizable2019}.
Clearly, existing force fields can be improved, for example through a more targeted choice of
reference data
\cite{wangApplicationMolecularDynamics2011,boothroydDevelopmentBenchmarkingOpen2023}. However, improvements can only be pushed so far before
encountering the intrinsic limitations of the underlying
functional form\cite{perroneLessonsLearnedMultiobjective2023}.
Increasing the flexibility by introducing
additional parameters, in turn, makes it increasingly difficult
to ensure transferability within conventional parameterisation
strategies.

In recent years, transferable machine-learned interatomic potentials (MLIPs) have emerged as a promising alternative to empirical force fields, enabling molecular dynamics across diverse chemical systems without system-specific retraining\cite{behlerFourGenerationsHighDimensional2021,unkeMachineLearningForce2021,friederichMachinelearnedPotentialsNextgeneration2021,noeMachineLearningMolecular2020,deringerMachineLearningInteratomic2019}.
Typically trained on quantum-mechanical reference data for isolated molecules, dimers and finite clusters, these potentials rely on the transferability of learned interactions to condensed-phase environments.
Notable models for organic chemistry include the ANI\cite{smithANI1DataSet2017,smithANI1ccxANI1xData2020,devereuxExtendingApplicabilityANI2020}, AIMNet\cite{zubatyukAccurateTransferableMultitask2019a,anstineAIMNet2NeuralNetwork}, Nutmeg\cite{eastmanNutmegSPICEModels2024}, UMA\cite{woodUMAFamilyUniversal} and MACE\cite{batatiaMACEHigherOrder2023,kovacsMACEOFFShortRangeTransferable2025} series of potentials.
The MACE-OFF family has shown promising results for liquid densities and enthalpies of vaporisation, with outliers tentatively attributed to its finite interaction range and limitations in training-set coverage\cite{kovacsMACEOFFShortRangeTransferable2025}.

Recent studies have extended the assessment of transferable MLIPs to thermodynamic response functions and phase equilibria of selected molecular liquids, including MACE-based potentials\cite{pichaTransferableNeural2025,pichaGRACEOFF2026,karandeSimulationsVaporLiquid2026}. However, systematic relationships between molecular chemistry and errors in the prediction of thermodynamic properties remain poorly characterised, limiting our understanding of which aspects of transferable MLIPs require further development.

Here, we address this gap using the Virtual Chemistry database of organic liquids, originally introduced by Caleman and coworkers to benchmark the \GAFF{} and \OPLSAA{} force fields\cite{calemanForceFieldBenchmark2012a,wangDevelopmentTestingGeneral2004,jorgensenDevelopmentTestingOPLS1996b}.
We evaluate five thermodynamic properties with \MACEOFF{}: density, isothermal compressibility, volumetric expansion coefficient, enthalpy of vaporisation and surface tension.
Starting from a dataset of 146 organic solvents, we compare the results with experimental data and the original \OPLSAA{} benchmarks.

Using a clustering analysis previously applied to empirical force fields\cite{smithInsightsVirtualChemistry2025}, we identify systematic relationships between molecular chemistry and prediction errors with the aim of establishing guidelines for the future development of transferable MLIPs.

\section{Methods}

\subsection{Simulation details}

MACE is an equivariant message-passing neural network that allows messages to carry higher-order geometric information about the atomic environment while preserving Euclidean symmetries\cite{batznerE3equivariantGraphNeural2022,satorrasEquivariantGraphNeural2021,schuttEquivariantMessagePassing2021,haghighatlariNewtonNetNewtonianMessage2022,klicperaGemNetUniversalDirectional2021, batatiaDesignSpaceE3Equivariant2022}. In particular,  MACE uses the atomic cluster expansion\cite{drautzAtomicClusterExpansion2019} as the convolution in each of its layers, enabling higher-body-order correlations to be represented within a systematically improvable framework\cite{batatiaMACEHigherOrder2023}. Several foundation models have been developed using this framework: the MACE-OFF family of potentials was developed for organic molecules\cite{kovacsMACEOFFShortRangeTransferable2025}. The core of the training set for MACE-OFF is the SPICE dataset\cite{eastmanSPICEDatasetDruglike2023}, with reference energies and forces computed at the $\omega$B97M-D3(BJ)/def2-TZVPPD level of theory. The original MACE-OFF23 models were developed in small, medium and large variants using SPICE, while MACE-OFF24(M) uses the enriched SPICE2 dataset, increasing the sampling of chemical space and adding solvated PubChem molecules, amino-acid--ligand pairs and water clusters\cite{eastmanNutmegSPICEModels2024}. MACE-OFF24(M) also uses an extended cutoff radius of 6.0~\AA{}, compared with 5.0~\AA{} for MACE-OFF23(M) \cite{kovacsMACEOFFShortRangeTransferable2025}.

The molecular topologies and structure files containing the atomic coordinates of the 146 systems were obtained from \url{https://virtualchemistry.org}.\cite{calemanForceFieldBenchmark2012a} Starting from the original 1000-molecule configurations, smaller simulation boxes containing 256 molecules were generated with the GROMACS software package, version 2023.2\cite{abraham_gromacs_2015}. A system size of 256 molecules was selected on the basis of finite-size density tests. The resulting systems were equilibrated with GROMACS before conversion to the LAMMPS input format. Following conversion, molecular dynamics simulations were performed using LAMMPS\cite{thompsonLAMMPSFlexibleSimulation2022} (2 April 2025 release), with energies and forces evaluated using the \MACEOFF{} potential, interfaced through the \texttt{symmetrix/mace} pair style\cite{kovacsMACEOFFShortRangeTransferable2025,batatiaFoundationModelAtomistic2025}. Three types of simulations, in the liquid and vapour phases, and at liquid-vapour phase coexistence were performed to calculate the corresponding thermodynamic properties according to Table \ref{tab:simulation_types}. We ran the simulations with periodic boundary conditions and an integration timestep of 0.001~ps. We saved the instantaneous potential and kinetic energies and the volume to disk every 10 timesteps for further analysis. The molecule-specific state points of the original Virtual Chemistry benchmark were used to allow direct comparison with the experimental and \OPLSAA{} reference data. The reference pressure was 1 bar for all liquid state simulations.

\begin{table}
\caption{\label{tab:simulation_types}Simulation characteristics for the different production simulation types.}
\begin{ruledtabular}
\begin{tabular}{lcccc}
Type& Length & Molecules & Ensemble & Properties \\
\hline
Liquid & 2~ns & 256 & NpT & $\rho$, $\Delta H_{\mathrm{vap}}$, $\alpha_P$, $\kappa_T$ \\
Vapour & 2~ns & 1   & NVT & $\Delta H_{\mathrm{vap}}$ \\
Coexistence & 1--2~ns & 256 & NVT & $\gamma$ \\
\end{tabular}
\end{ruledtabular}
\end{table}

In all liquid state simulations, we used the Nos\'e--Hoover algorithm for temperature coupling \cite{nose_molecular_1984,hoover_canonical_1985}, with a time constant of 1~ps, which is in the range of time scales for intermolecular collisions, as recommended by Holian and coworkers \cite{holian_thermostatted_1995}. We first performed simulations in the canonical (NVT) ensemble to equilibrate the systems at the target temperature with a 50 ps run. A pressure-screening criterion was then applied over the last 10~ps interval of the NVT run. Configurations with a mean pressure greater than or equal to 2~bar were flagged. Those flagged were rescaled relative to the original simulation box length in GROMACS, using successive box length scaling factors of 1.1, 1.2, 1.3, 1.4, and 1.5, and the NVT equilibration step in LAMMPS was repeated. The first configuration satisfying the pressure criterion was used as the input for the production isothermal-isobaric (NpT) simulation. Eight systems did not satisfy the pressure criterion for any scaling: trichloromethane (chloroform), 1,2,3,4-tetrafluorobenzene, dichloromethane, pentachloroethane, dichlorofluoromethane, 1,2,3,5-tetrafluorobenzene, 1,1-dichloroethene, 1,1,2,2-tetrachloroethane, suggesting that the MACE-OFF24(M) was not able to yield the correct phase (liquid) at the chosen thermodynamic point. 

These eight systems, all of them halogenated compounds, were excluded from the subsequent runs. One system, ethylbenzene, was also excluded prior to equilibration, as its topology file was missing from the Virtual Chemistry database. For the remaining 137 systems, we then performed 2~ns NpT simulations at 1~bar using the Nos\'e--Hoover barostat with a time constant of 2~ps.

For the vapour state simulations, each system contained a single molecule and 2~ns long trajectories were computed in the NVT ensemble using Langevin temperature coupling with a time constant of 1~ps. The liquid-vapour coexistence simulation systems were generated from the equilibrated liquid boxes by increasing the simulation-cell length in the $z$ direction by a factor of three, generating a simulation box with two liquid-vapour interfaces. liquid-vapour coexistence simulations of 1--2 ns, depending on the system, were performed in the NVT ensemble using a Nos\'e--Hoover thermostat with a time constant of 1~ps.

\subsection{Thermodynamic Properties}

The density $\rho$ is given by the mean instantaneous density in the liquid state simulations. The enthalpy of vaporisation, $\Delta H_{\mathrm{vap}}$, can be calculated as the difference between the gas- and liquid-phase enthalpies,

\begin{equation}
\Delta H_{\mathrm{vap}}
=
\langle E_{\mathrm{pot}}^{(g)} \rangle
+ k_{\mathrm{B}}T
-
\frac{
\langle E_{\mathrm{pot}}^{(l)} \rangle
+ P\langle V \rangle
}{N},
\end{equation}

where $E_{\mathrm{pot}}^{(g)}$ and $E_{\mathrm{pot}}^{(l)}$ are the potential energies of the isolated gas-phase molecule and the liquid system, obtained from the vapour and liquid state simulations, respectively. $N=256$ is the number of molecules in the liquid system, $P=1$~bar is the pressure, $V$ is the volume of the simulation box, $k_{\mathrm{B}}$ is the Boltzmann constant, and $T$ is the absolute temperature. Angular brackets denote time averages in the chosen ensemble over the analysed portion of the trajectory.

The fluctuation properties $\alpha_P$ (the volumetric expansion coefficient) and $\kappa_T$ (the isothermal compressibility) are calculated from the liquid state simulations. $\alpha_P$ is given by

\begin{equation}
\alpha_P
=
\frac{
\langle \delta V \delta H \rangle
}{
k_{\mathrm{B}}T^2\langle V \rangle
},
\end{equation}

where $H$ is the enthalpy and $\delta$ indicates the fluctuations:

\begin{equation}
\delta V = V-\langle V\rangle,
\qquad
\delta H = H-\langle H\rangle.
\end{equation}

The instantaneous enthalpy was evaluated as

\begin{equation}
H = E_{\mathrm{tot}} + PV,
\end{equation}

where $E_{\mathrm{tot}}$ is the total energy of the system. The isothermal compressibility $\kappa_T$ can be calculated from the volume fluctuations according to

\begin{equation}
\kappa_T
=
\frac{
\langle \delta V^2 \rangle
}{
k_{\mathrm{B}}T\langle V\rangle
}.
\end{equation}

The surface tension $\gamma$ can be calculated from the anisotropy of the pressure tensor in the liquid-vapour coexistence simulations according to

\begin{equation}
\gamma
=
\frac{L_z}{2}
\left[
\left\langle P_{zz}\right\rangle
-
\frac{
\left\langle P_{xx}\right\rangle+
\left\langle P_{yy}\right\rangle
}{2}
\right],
\end{equation}

where $L_z$ is the simulation--cell length perpendicular to the liquid-vapour interfaces, and $P_{xx}$, $P_{yy}$, and $P_{zz}$ are the diagonal components of the pressure tensor in the $x$, $y$, and $z$ directions, respectively.

Only the equilibrated portions of the production trajectories were used to calculate the thermodynamic properties. Equilibration times for the liquid state trajectories were determined using the Robust Equilibration Detection (RED) method.\cite{clarkRobustAutomatedTruncation2024} The potential energy and density time series were first averaged over non-overlapping blocks of 100 samples. The equilibration time was then determined independently for each quantity using the minimum of the squared standard error (\texttt{min\_sse}) criterion. In the automated fitting procedure, the maximum of the energy cutoff, density cutoff, and 250~ps was used as the equilibration cutoff. Systems for which the energy and density cutoffs differed by more than 500~ps were flagged, and the energy and density time series were visually inspected for all systems to validate the cutoff used. Where visual inspection indicated that the automated cutoff was overly conservative, or that unequilibrated behaviour, such as large fluctuations in density or potential-energy drift, remained after the cutoff, the equilibration cutoff was adjusted manually. For the vapour state trajectories, equilibration was determined from the block-averaged potential energy using the same criterion, with a minimum cutoff of 100~ps.

For all simulations, error estimates were based on block averaging over 20 non-overlapping blocks from the equilibrated portion of each trajectory, with the standard error calculated as $\sigma/\sqrt{20}$, where \(\sigma\) is the standard deviation of the block estimates.

In the clustering analysis, molecules were classified using hierarchical agglomerative clustering with Ward's linkage as implemented in scikit-learn\cite{pedregosa2011sklearn}. Starting with each molecule in a separate cluster, the method successively merges the pair of clusters that produces the smallest increase in the within-cluster sum of squared distances from the cluster centroids. Eight molecular descriptors were calculated from SMILES using RDKit\cite{rdkit}: molecular weight; $\log_{10}K_{\mathrm{ow}}$, the logarithm of the octanol/water partition coefficient estimated using the atom-contribution method of Wildman and Crippen\cite{wildman1999prediction}; topological polar surface area (TPSA), estimated by summing parameterised contributions from nitrogen- and oxygen-centred molecular fragments\cite{ertl2000fast}; the numbers of hydrogen-bond donors and acceptors, identified using chemical substructure rules that account for atom type, hydrogen attachment, valence and charge; the number of rotatable bonds, identified using RDKit's default criteria, which exclude ring bonds, terminal bonds and certain restricted linkages, including amide C--N and ester acyl C--O bonds; the numbers of rings and halogen atoms (F, Cl, Br and I); and minimum atomic degree, defined as the smallest number of directly bonded neighbours of any atom in the SMILES-derived molecular graph, with implicit hydrogens excluded. Descriptors were standardised to zero mean and unit variance before clustering. Seven clusters were selected to obtain chemically interpretable groups while avoiding the highly uneven cluster sizes observed with fewer clusters. The clusters were labelled according to their predominant chemical characteristics as polyfunctional H-bonding ($N=7$), substituted aromatics ($N=25$), small heterocycles ($N=13$), esters and nitro ($N=22$), small polar ($N=42$), flexible aliphatics ($N=8$), and halogenated ($N=20$).

\section{Results}

\begin{figure}[htbp]
    \centering
    \includegraphics[width=0.92\columnwidth]{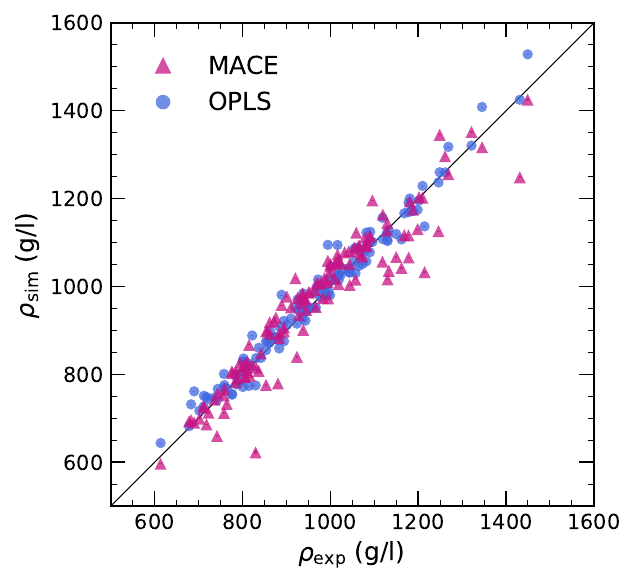}
    \caption{\raggedright{}Correlation between density, \(\rho\), calculated using the \OPLSAA{} (circles) and \MACEOFF{} (triangles) force fields, and experimental results.}
    \label{fig:density_correlation}
\end{figure}

\begin{figure}[htbp]
    \centering
    \includegraphics[width=0.86\columnwidth]{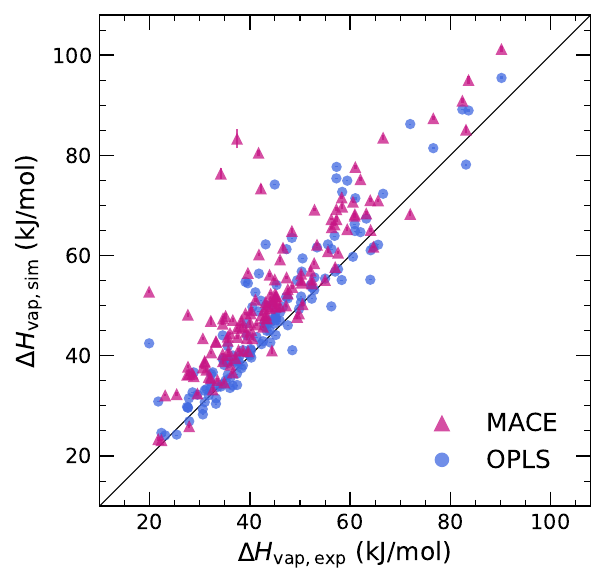}
    \caption{\raggedright{}Correlation between enthalpy of vaporisation, $\Delta H_{vap}$, calculated using the \OPLSAA{} (circles) and \MACEOFF{} (triangles) force fields, and experimental results.}
    \label{fig:enthalpy_correlation}
\end{figure}

\begin{figure}[htbp]
    \centering
    \includegraphics[width=0.85\columnwidth]{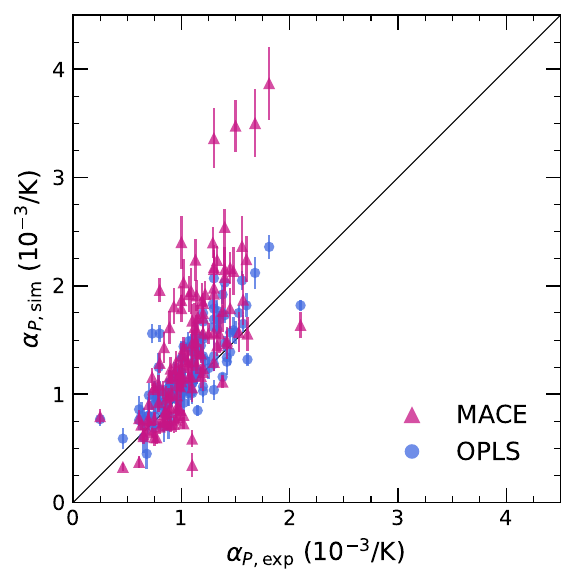}
    \caption{\raggedright{}Correlation between volumetric expansion coefficient, $\alpha_{P}$, calculated using the \OPLSAA{} (circles) and \MACEOFF{} (triangles) force fields, and experimental results.}
    \label{fig:expans_correlation}
\end{figure}

\begin{figure}[htbp]
    \centering
    \includegraphics[width=0.81\columnwidth]{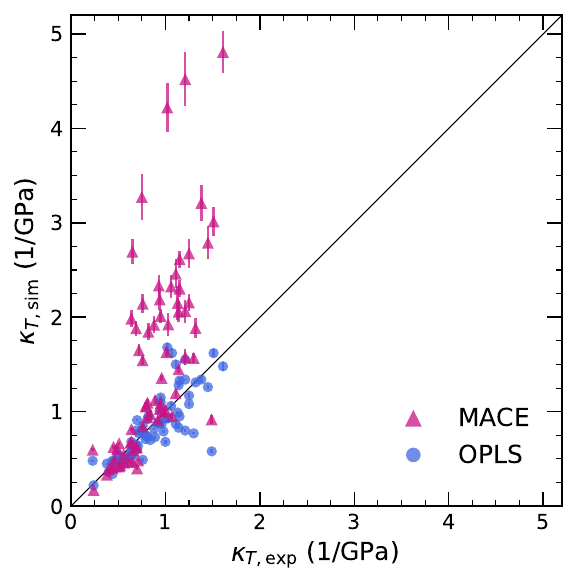}
    \caption{\raggedright{}Correlation between isothermal compressibility, $\kappa_T$, calculated using the \OPLSAA{} (circles) and \MACEOFF{} (triangles) force fields, and experimental results.}
    \label{fig:compressibility_correlation}
\end{figure}

\begin{figure}[htbp]
    \centering
    \includegraphics[width=0.85\columnwidth]{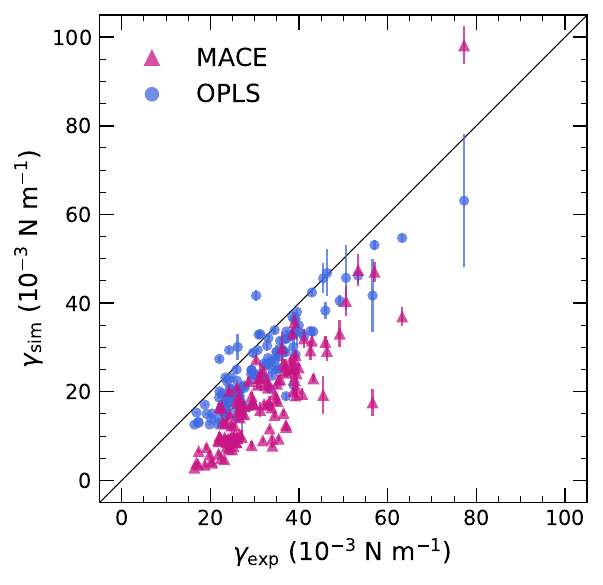}
    \caption{\raggedright{}Correlation between surface tension, $\gamma$, calculated using the \OPLSAA{} (circles) and \MACEOFF{} (triangles) force fields, and experimental results.}
    \label{fig:surface_tension_correlation}
\end{figure}

Correlations between experimental values and those computed using MACE-OFF24(M) and OPLS for five thermodynamic properties are plotted in Figures \ref{fig:density_correlation}-\ref{fig:surface_tension_correlation}. The mean absolute error (MAE) and mean relative absolute error (MRAE) for each property and force field are reported in Table~\ref{tab:errors}. The complete values, along with the names of the molecules, their formula, molecular weight, CAS number, and ChemSpider ID are given in the Supporting Information. Experimental values and OPLS simulation results were taken from the Virtual Chemistry benchmark of Caleman et al. \cite{calemanForceFieldBenchmark2012a}. The experimental reference values include both direct experimental measurements and values derived from temperature-dependent correlations fitted to experimental data.

\paragraph{Density.}
Density is reproduced with good accuracy by both force fields (Figure~\ref{fig:density_correlation}), with MAE values of 40.07 and 24.15 g/l and MRAE values of 3.89\% and 2.37\% for \MACEOFF{} and \OPLSAA{}, respectively. The individual predictions show greater scatter around the line $y=x$ for \MACEOFF{}, including several pronounced underestimations, whereas \OPLSAA{} predictions are more tightly clustered. Nevertheless, the predictions are strongly correlated with experiment, with $R^2$ values of 0.951 and 0.985, respectively.

\paragraph{Enthalpy of Vaporisation.}
The enthalpy of vaporisation also correlates well with experimental data (Figure~\ref{fig:enthalpy_correlation}), with $R^2$ values of 0.735 for \MACEOFF{} and 0.840 for \OPLSAA{}. Both force fields tend to overestimate $\Delta H_{\mathrm{vap}}$ compared to the experimental values, with most predicted values lying above the line $y=x$. The MAE values are 8.18 and 4.63~kJ/mol, with MRAEs of 20.40\% and 10.85\% for \MACEOFF{} and \OPLSAA{}, respectively. The larger errors for \MACEOFF{} are accompanied by greater scatter, with four pronounced outliers lying above the main distribution of predictions at experimental enthalpies around 40~kJ/mol and predicted enthalpies around 80~kJ/mol, corresponding to an overestimation by approximately a factor of two. All four are halogenated compounds: 1,2-dibromopropane, 1,2-dibromoethane, dibromomethane and 2-iodopropane.

\paragraph{Volumetric Expansion Coefficient.}
The volumetric expansion coefficient (Figure~\ref{fig:expans_correlation}) is also generally overestimated by both force fields, with a slope of $a=1.216$ for \MACEOFF{} compared to $a=0.853$ for \OPLSAA{}. The MAE values are 0.401 and 0.199 ($10^{-3}$~K$^{-1}$), with MRAEs of 36.94\% and 20.26\% for \MACEOFF{} and \OPLSAA{}, respectively. There is considerable scatter above the line $y=x$ for both force fields, particularly \MACEOFF{}, with four pronounced outliers lying above the main distribution of predictions, for which the predicted values exceed twice the experimental values: dimethoxymethane, 2-methylpropane, methoxymethane and chloroethane.

\paragraph{Isothermal Compressibility.}
The greatest discrepancy between the two force fields is observed for isothermal compressibility (Figure~\ref{fig:compressibility_correlation}). The MAE values are 0.674 and 0.145~GPa$^{-1}$, with MRAEs of 71.64\% and 16.62\% for \MACEOFF{} and \OPLSAA{}, respectively. For liquids with lower experimental $\kappa_T$, both force fields predict experimental values with comparable accuracy, whereas at higher experimental $\kappa_T$, \MACEOFF{} exhibits considerably greater scatter, with several pronounced overestimations exceeding three times the experimental values. The correlations with experiment are the weakest of the five properties investigated, with $R^2$ values of 0.473 and 0.629 for \MACEOFF{} and \OPLSAA{}, respectively.

\paragraph{Surface Tension.}
Surface tension (Figure~\ref{fig:surface_tension_correlation}) is generally underestimated by both force fields, with a lower regression slope ($a=0.808$ compared with $0.906$) and more negative intercept ($b=-9.67$ compared with $-3.69$ mN/m) for \MACEOFF{} than for \OPLSAA{}. The MAE values are 14.36 and 6.29 mN/m, with MRAEs of 48.1\% and 20.8\% for \MACEOFF{} and \OPLSAA{}, respectively. Nevertheless, both force fields show reasonably good correlations with experiment, with $R^2$ values of 0.679 and 0.819 for \MACEOFF{} and \OPLSAA{}, respectively.

\subsection{Clustering Analysis}

\begin{figure*}[tp]
    \centering
    \includegraphics[width=\textwidth]{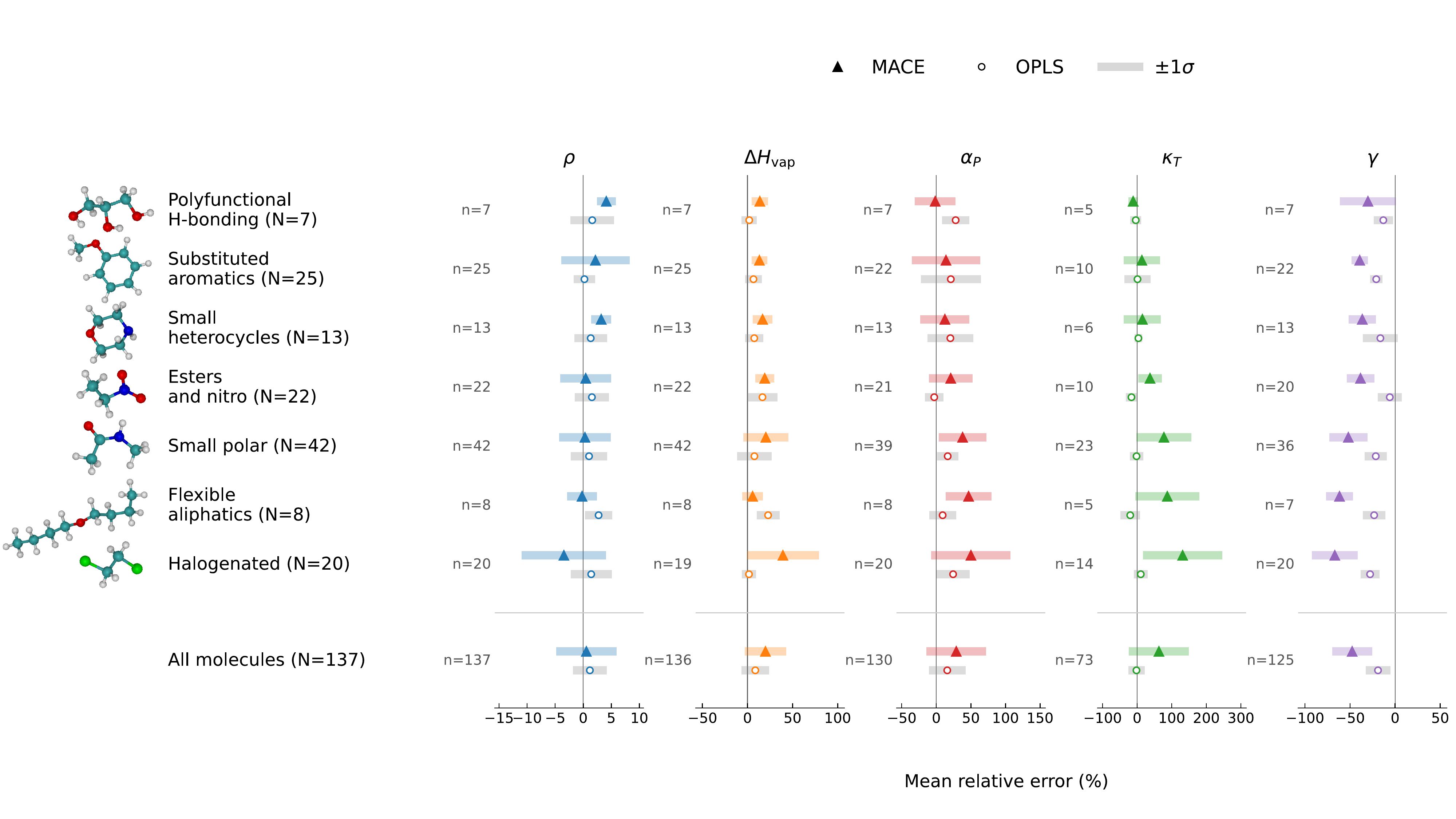}
    \caption{Mean signed relative errors (\%) in density, enthalpy of vaporisation, volumetric expansion coefficient, isothermal compressibility and surface tension predicted by \MACEOFF{} and \OPLSAA{} across seven molecular clusters and the complete dataset. Filled triangles represent \MACEOFF{} and open circles represent \OPLSAA{}, with horizontal bars indicating $\pm 1$ standard deviation. $N$ denotes the total number of molecules in each cluster, while $n$ indicates the number of molecules in each cluster with available experimental data for each property. A representative molecule from each cluster is shown on the left.}
    \label{fig:clusterings}
\end{figure*}

To investigate the dependence of the errors on molecular chemistry, the 137 liquids were classified into seven clusters according to their molecular descriptors. The mean signed relative error was calculated by averaging the percentage deviations of simulated values from experiment within each cluster. Unlike the MRAE reported in Table~\ref{tab:errors}, this measure retains the signs of the individual deviations, allowing chemistry-dependent trends in overestimation and underestimation to be identified. The mean signed relative errors for each cluster and thermodynamic property are compared in Figure~\ref{fig:clusterings}.

For \MACEOFF{}, halogenated compounds show the largest positive mean signed relative errors in enthalpy of vaporisation, isothermal compressibility and volumetric expansion coefficient, and the second-largest mean signed relative density error in magnitude ($-3.44\%$). For \OPLSAA{}, flexible aliphatics show the largest mean signed relative errors in magnitude for density, enthalpy of vaporisation and isothermal compressibility, while the polyfunctional H-bonding cluster has the largest mean signed relative error for the volumetric expansion coefficient. The magnitudes of the mean signed relative errors are generally larger for \MACEOFF{} than for \OPLSAA{}, consistent with the relative performance indicated by the overall MRAEs in Table~\ref{tab:errors}. Notable exceptions include the enthalpy of vaporisation of the flexible aliphatics cluster (\MACEOFF{}: 5.67\%; \OPLSAA{}: 22.86\%) and the volumetric expansion coefficient of polyfunctional H-bonding (\MACEOFF{}: $-1.59\%$; \OPLSAA{}: 28.00\%).

Density tends to have a positive mean signed relative error across the clusters for both force fields, apart from the halogenated cluster ($-3.44\%$) and flexible aliphatics ($-0.21\%$) for \MACEOFF{}. For enthalpy of vaporisation, both force fields have positive mean signed relative errors across all seven clusters. The most pronounced cluster-dependent deviations occur for isothermal compressibility. \MACEOFF{} overestimates this property on average across every cluster apart from polyfunctional H-bonding, for which both \MACEOFF{} and \OPLSAA{} underestimate it. For \MACEOFF{}, the mean signed relative errors for the two fluctuation properties, isothermal compressibility and volumetric expansion coefficient, follow a consistent pattern across the clusters, with the largest overestimations for both occurring in halogenated compounds, followed by flexible aliphatics and small polar molecules.  For surface tension, both force fields exhibit negative mean signed relative errors across all seven clusters, with larger underestimations for \MACEOFF{}. For \MACEOFF{}, the trend across clusters appears to be reversed in sign relative to the two fluctuation properties, with halogenated compounds, flexible aliphatics and small polar molecules showing the largest deviations in opposite directions.

\begin{table}[t]
\caption{\label{tab:errors}
Mean absolute error (MAE), mean relative absolute errors (MRAE), the squared Pearson correlation coefficient $R^2$ and the slope \(a\) and intercept \(b\) of a linear fit calculated to experimental values according to $y_{\mathrm{sim}} = ay_{\mathrm{exp}} + b$. MAE and $b$ are expressed in the units indicated for each property. $N$ is the number systems for which a reference value is available.}

\footnotesize
\setlength{\tabcolsep}{3pt}

\begin{ruledtabular}
\begin{tabular}{lrrrrrr}

Force field & $N$ & MAE & MRAE (\%) & $R^2$ & $a$ & $b$ \\
\hline

\multicolumn{7}{c}{\rule{0pt}{3.5ex}$\rho$ (g/l)} \\[5pt]
MACE & 137 & 40.07 & 3.89 & 0.951 & 1.046 & -22.645 \\
OPLS & 137 & 24.15 & 2.37 & 0.985 & 0.995 & 13.720 \\[8pt]

\multicolumn{7}{c}{$\Delta H_{\mathrm{vap}}$ (kJ/mol)} \\[5pt]
MACE & 136 & 8.18 & 20.40 & 0.735 & 0.958 & 9.234 \\
OPLS & 136 & 4.63 & 10.85 & 0.840 & 0.933 & 4.988 \\[8pt]

\multicolumn{7}{c}{$\alpha_P$ ($10^{-3}$/K)} \\[5pt]
MACE & 130 & 0.401 & 36.94 & 0.508 & 1.216 & -0.097 \\
OPLS & 130 & 0.199 & 20.26 & 0.635 & 0.853 & 0.284 \\[8pt]

\multicolumn{7}{c}{$\kappa_T$ (1/GPa)} \\[5pt]
MACE & 73 & 0.674 & 71.64 & 0.473 & 1.162 & -0.083 \\
OPLS & 73 & 0.145 & 16.62 & 0.629 & 0.735 & 0.142 \\[8pt]

\multicolumn{7}{c}{$\gamma$ ($10^{-3}$ N $m^{-1}$)} \\[5pt]
MACE & 125 & 14.36 & 48.1 & 0.679 & 0.808 & -9.67 \\
OPLS & 125 & 6.29 & 20.8 & 0.819 & 0.906 & -3.69 \\

\end{tabular}
\end{ruledtabular}
\end{table}

We have used the Spearman rank correlation coefficients $r_s$ \cite{spearmanProofMeasurementAssociation1904} to assess associations between individual molecular descriptors and the signed relative errors of \MACEOFF{}. The coefficient is calculated as the Pearson correlation coefficient between the ranks of the two variables, rather than between their actual values. It therefore quantifies the strength and direction of a monotonic relationship without requiring it to be linear. For example, if three molecules containing one, two and three halogen atoms have signed relative errors of $-30\%$, $-10\%$ and $-5\%$, respectively, then $r_s=+1$, since the ordering (i.e., the rank) of the errors coincides with that of the halogen counts, despite their nonlinear relationship. Reversing the ordering of the errors would yield $r_s=-1$, while values close to zero indicate a weak or absent monotonic association.

\begin{figure}[htbp]
    \centering
    \includegraphics[width=1\columnwidth]{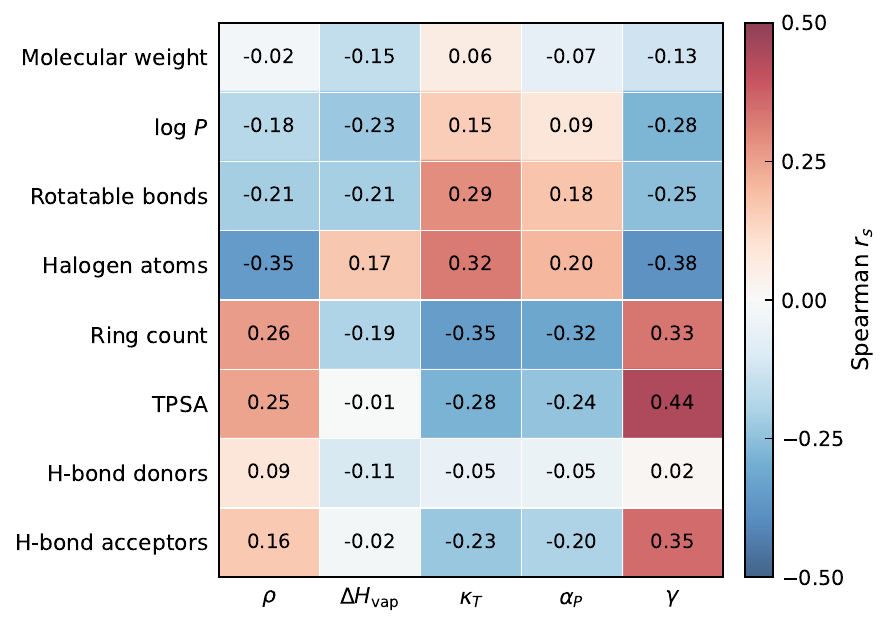}
    \caption{\raggedright{}Spearman rank correlation coefficients ($r_s$) between molecular descriptors and the signed relative errors in density, enthalpy of vaporisation, isothermal compressibility, volumetric expansion coefficient and surface tension predicted by \MACEOFF{}.}
    \label{fig:spearman}
\end{figure}

The resulting correlations are presented in Figure~\ref{fig:spearman}. The strongest correlation for density is observed with halogen count ($r_s=-0.35$). For isothermal compressibility, the largest correlations are associated with ring count ($r_s=-0.35$) and halogen count ($r_s=0.32$). Ring count is also negatively correlated with the volumetric expansion coefficient error ($r_s=-0.32$). For surface tension, the largest correlation is observed with TPSA ($r_s=0.44$), while halogen count is negatively correlated with the error ($r_s=-0.38$). Overall, correlations with individual molecular descriptors are relatively modest, with absolute coefficients not exceeding 0.44.

\section{Discussion}

Overall, \MACEOFF{} reproduces density and enthalpy of vaporisation reasonably well, with values strongly correlated with experiment, but the isothermal compressibility, volumetric expansion coefficient and surface tension are more difficult to predict with both \MACEOFF{} and \OPLSAA{}. This is somewhat expected for the fluctuation properties, since while density and enthalpy of vaporisation both follow directly from the ensemble average of a property, isothermal compressibility depends on volume fluctuations and the volumetric expansion coefficient on correlated volume and enthalpy fluctuations. Accurate prediction of these properties therefore requires the models to reproduce the quadratic expansion of the Gibbs free energy with respect to temperature and pressure.
Finite-size effects may contribute to the errors, since the 256-molecule simulation boxes used here are smaller than the 1000-molecule boxes employed by Caleman et al.\cite{calemanForceFieldBenchmark2012a}. The system size was chosen based on density tests and as a compromise between computational cost and accuracy, without explicitly assessing the convergence of the fluctuation properties with box size. However, for liquids with comparable experimental compressibilities, \MACEOFF{} reproduces some values accurately while overestimating others by factors of four to five. 
The pronounced dependence of these deviations on molecular chemistry suggests that inaccuracies in the predicted free-energy surface may play a significant role, although contributions from finite-size effects and numerical aspects of the NpT simulations cannot be entirely excluded.

The surface tension is known to be difficult to predict with non-polarisable force fields such as \OPLSAA{}, with underestimation attributed to insufficiently strong intermolecular interactions at the liquid-vapour interface\cite{calemanForceFieldBenchmark2012a}. SPICE2, which forms the core of the training data for \MACEOFF{}, does not include liquid-vapour interfacial configurations. Previous work with MLIPs has demonstrated that including inhomogeneous liquid configurations in the training data improves the accuracy of interfacial forces and energies \cite{fazelImprovingReliabilityMachine2024}. The surface-tension errors observed here may therefore arise from insufficient representation of interfacial configurations in the training data and the absence of interactions beyond the effective cutoff of \MACEOFF{}.
 
Halogenated compounds are particularly problematic for \MACEOFF{}, as shown by Figures \ref{fig:clusterings} and \ref{fig:spearman}, with an underestimation of density (-3.44\%) and surface tension (-66.93\%) and considerable overestimations of enthalpy of vaporisation (39.31\%), volumetric expansion coefficient (50.08\%) and isothermal compressibility (131.47\%). The correlations between halogen count and the density ($r_s=-0.35$) and compressibility errors ($r_s=0.32$) further support this. Notably, all eight systems excluded for failing the pressure-screening criterion were halogenated compounds, indicating additional difficulties with simulating these systems that are not reflected in the reported property errors. 

These errors could in principle arise from insufficient representation of the relevant intermolecular interactions in the SPICE2 training data, as  only  869 (0.25\%)  of the 345,676 configurations in the DES370K dimer subset of SPICE2 contain two halogenated molecules, suggesting limited coverage of interactions relevant to pure halogenated liquids within this subset. 
Our findings are consistent with Kov\'acs et al., who identified polychlorinated and dibromo-containing compounds among the largest density outliers for the MACE-OFF23 models \cite{kovacsMACEOFFShortRangeTransferable2025}. Small molecules containing multiple chlorine or bromine atoms in close proximity were already identified as problematic
for both GAFF and OPLS by Caleman et al.
\cite{calemanForceFieldBenchmark2012a},
who suggested that these deviations might arise from the
overlap of atomic interaction sites. 
A possible shared physical mechanism could be represented by the departure from pairwise additivity in dispersion interactions, 
including what Dobson classified as type-A and type-B
non-additivity
\cite{dobsonBeyondPairwiseAdditivity2014,grimmeDispersionCorrectedMeanField2016}.
Although D3 can incorporate the leading
contribution to type-B non-additivity through the three-body
Axilrod--Teller--Muto (ATM) term, the SPICE2 reference calculations
employed the D3 Becke-Johnson (BJ) damping without the ATM correction
\cite{najibiNonlocalKernel2018,grimmeDispersionCorrectedMeanField2016,eastmanNutmegSPICEModels2024}.
Disentangling the effects of insufficient training-set coverage
from limitations inherited from the reference electronic
structure method would require further investigation.

The overprediction of enthalpy of vaporisation by \MACEOFF{} across all seven clusters may suggest the overstabilisation of the liquid relative to the gas phase arising from an overestimation of attractive intermolecular interactions. Kov\'acs et al. also reported a systematic offset in the enthalpy of vaporisation predicted by MACE-OFF23(M), but in the opposite direction. They suggested that the underprediction could arise from intermolecular interactions beyond the effective cutoff or interactions insufficiently represented in the training data. 

Comparing with \OPLSAA{}, we find that the empirical force field has smaller errors across all the investigated properties, which is not unexpected given that it has been parameterised against condensed-phase thermodynamic properties, particularly density and enthalpy of vaporisation. In contrast, \MACEOFF{} is trained on quantum-mechanical energies and forces without direct fitting to experimental liquid properties, a distinction which is important when interpreting the comparisons. Nevertheless, \MACEOFF{} gives smaller mean signed errors for certain properties and functional groups, including the enthalpy of vaporisation of flexible aliphatics and the volumetric expansion coefficient of polyfunctional H-bonding compounds. It also gives smaller mean density errors for esters and nitro compounds, small polar molecules and flexible aliphatics, although these results may reflect cancellation of errors within the clusters rather than more accurate individual predictions.

\section{Conclusions}
We have systematically assessed the ability of MACE-OFF24(M), a representative transferable MLIP for organic molecules, to predict five thermodynamic properties, starting from a benchmark of 146 organic liquids from the Virtual Chemistry database. The chemistry-dependent errors observed here suggest that the thermodynamic properties of liquids can provide useful indications as to which intermolecular configurations should be included in the training datasets of transferable MLIPs. Halogenated liquids provide a particularly clear example: despite the presence of halogenated molecules in SPICE2, interactions between them are scarcely represented in the DES370K dimer subset. A similar argument can be made for liquid-vapour interfacial configurations, which are absent from SPICE2 and whose inclusion in the training data may help overcome the systematic underestimation of surface tension. The benefits of enriching the training datasets in this way could be assessed separately from those associated with the choice of electronic structure method and the inclusion of explicit long-range interactions. More generally, the analysis presented here provides a framework for guiding the development of transferable MLIPs and assessing whether improvements in their description of intermolecular interactions translate into more accurate predictions of thermodynamic properties across different molecular chemistries.

\begin{acknowledgments}

The authors acknowledge computational resources awarded through the EuroHPC Regular Access call on MareNostrum 5, hosted by the Barcelona Supercomputing Center (BSC), under proposal No. EHPC-REG-2025R01-138. This work was also supported by access to the SIGH cluster at the UCL Department of Chemical Engineering. The authors also acknowledge the use of the UCL Myriad High Performance Computing Facility (Myriad@UCL), and associated support services, in the completion of this work.
\end{acknowledgments}

\bibliography{bibliography}

\end{document}